\documentclass[aps, prl, twocolumn, amsmath, amssymb, nofootinbib, superscriptaddress]{revtex4-2}
\usepackage{hyperref}
\hypersetup{
    colorlinks = true,
    linkcolor = [rgb]{0.70, 0.13, 0.13},
    citecolor = [rgb]{0.25, 0.41, 0.88},
    urlcolor = [rgb]{0.25, 0.41, 0.88}
}
\usepackage{amsmath}
\usepackage{amsfonts}
\usepackage{amssymb}
\usepackage{pifont} 
\usepackage{mathtools}
\usepackage{bm}
\usepackage{cases}
\usepackage{braket}
\usepackage{gensymb}
\usepackage[version=4]{mhchem}
\usepackage{graphicx}
\usepackage{cleveref}
\usepackage{subfigure} 
\usepackage{booktabs} 
\usepackage{makecell}
 \usepackage{enumitem}
\allowdisplaybreaks%

\begin{document}

\title{Weak Mott insulating Kitaev magnets and their Majoranalogy}

\author{Hongquan Lyu}
\altaffiliation{These authors contributed equally to this work}
\affiliation{International Center for Quantum Materials, School of Physics, Peking University, Beijing 100871, China}
\author{Si-Yu Pan}
\altaffiliation{These authors contributed equally to this work}
\affiliation{International Center for Quantum Materials, School of Physics, Peking University, Beijing 100871, China}
\author{Zhengxing Liu}
\email{liuzxphys@ruc.edu.cn}
\affiliation{School of Physics and Beijing Key Laboratory of Opto-electronic Functional Materials and Micro-nano Devices, Renmin University of China, Beijing, 100872, China}
\author{Gang v.~Chen}
\email{chenxray@pku.edu.cn}
\affiliation{International Center for Quantum Materials, School of Physics, Peking University, Beijing 100871, China}
\affiliation{Collaborative Innovation Center of Quantum Matter, 100871, Beijing, China}
\affiliation{Beijing Key Laboratory of Quantum Devices, Peking University, Beijing 100871, China}

\begin{abstract}
Most existing Kitaev magnets behave more like weak Mott insulators with 
a moderate charge gap. With this view, we initiate the theory from the 
extended Hubbard model in the weak Mott regime instead of the prevailing 
pairwise spin models. 
The effective spin model includes the ring-exchange interactions 
beyond the pairwise spin exchange, such as Heisenberg, Kitaev interactions, 
and/or other pseudo-dipole interactions. 
In the absence of an external magnetic field, 
the dominant ring-exchange contribution is the four-site term. 
Guided by the bond anisotropy of the Kitaev interaction,  
we retain the ring-exchange components that preserve the exact solvability, 
yielding an extended Kitaev model of free Majorana fermions coupled 
to a static $\mathbb Z_2$ gauge field. Within a variational framework, 
several unconventional flux configurations are identified 
as the ring-exchange couplings vary. 
The gapless phases exhibit diverse Majorana Fermi surfaces,
that are understood from the Lifshitz transitions 
in the Majorana spectrum and/or the emergence of complex flux configurations. 
We calculate the SC-RIXS intensity for each phase. 
Finally, the experimental relevance of this work is discussed. 
\end{abstract}

\maketitle  

\noindent\emph{Introduction.}---There have been a great interest and activities 
in Kitaev materials~\cite{jackeli2009mottSOC}. 
The original proposal was on the $5d$ compound iridates~\cite{rau2016spinorbit} 
with various lattice geometries. 
Later, the $4d$ compound $\alpha$-RuCl$_3$ was proposed~\cite{plumb2014rucl, takagi2019concept} 
and is still under active investigation. 
The advantage of $\alpha$-RuCl$_3$ over the iridates is more 
on the practical side of being neutron friendly. 
Quite recently, Kitaev materials have been extended to 
the $3d$ transition metal compounds with the Co magnetic ions, 
such as Na$_2$Co$_2$TeO$_6$~\cite{liu2020kitaev, sano2018kitaevheisenberg, liu2018pseudospin},
and the $4f$ rare-earth magnets~\cite{Motome2019prb,Motome2024prb,FeiYeLi2017prb,ChangleLiu2018prb,ChangleLiu2019prb}.
Although almost all these Kitaev materials or Kitaev material candidates 
develop magnetic orders 
at low temperatures, 
the behaviour in magnetic fields is quite rich~\cite{yang2023magnetic,
hwang2022identification,kasahara2022quantized,kasahara2018majorana, majoranafermion} 
and may support the gapped Kitaev spin liquid that was proposed 
in the original Kitaev's work. Microscopically, 
various symmetry-allowed spin interactions beyond the Kitaev model 
were introduced and analyzed~\cite{rau2014generica,wang2024multinode, 
zhang2019vison, zhang2020kitaevs, li2021identification, wang2023effecta}, 
where the full spin models 
are quite complicated if next nearest and longer-bond interactions are included. 
Phenomenologically, however, the observation of 
the half-quantized thermal Hall effect has been claimed for $\alpha$-RuCl$_3$, 
and has been analyzed carefully from the coupling between the Majorana fermion 
and the thermal phonons assuming the realization of the gapped Kitaev spin liquid 
in the system~\cite{Balent2018QuantizatizedThermalHall,Rorsh2018QuantizedThermalHall}. 
More remarkably, the angular dependence of the thermal Hall signal 
on the field is compatible from the prediction based on the pure Kitaev model. 
Inspired by these developments, we examine other possible aspects of 
the microscopics and the physical consequences of these Kitaev materials.

Many of the $4d$/$5d$ materials have relatively small charge gaps 
and can probably be considered as weak Mott insulators. 
This is due to several factors. ~\cite{gao2019weakmott}
For a long time, it was thought that, the $4d$/$5d$ electrons have rather 
extended wavefunctions and thus lead to a large bandwidth and a reduced local electron interaction, 
the correlation physics is less likely compared to the $3d$ counterparts.  
From the more modern view ~\cite{katukuri2014kitaev, takayama2015hyperhoneycomb,rau2016spinorbit,plumb2014rucl, takagi2019concept}, the strong spin-orbit coupling (SOC)
twists the electron hopping and splits the $4d$/$5d$ electron bands into 
multiple subbands such that each subband has a reduced bandwidth.
This effectively enhances the correlation and renders the 
possibility of correlation physics in these materials. 
Nevertheless, the correlation is not as strong as the $3d$ counterparts, 
and the $4d$/$5d$ materials are more likely to be in the intermediate correlation regime.
Thus, the weak Mott insulating regime is likely to be more relevant. 
Both iridates and $\alpha$-RuCl$_3$ are based on $4d/5d$ electrons,
 and these materials do have a relatively smaller Mott gap compared to the 
 $3d$ counterparts. 
 In this Letter, we view the Kitaev materials as weak Mott insulators and 
 analyze the consequences by considering higher order perturbations. 
 We do not intend to be quantitative nor comprehensive for any specific material, 
 but rather to add a previously unexplored perspective to the field of Kitaev magnet 
 via solvable effective models.

For weak Mott insulators, we start from an extended Hubbard model. 
In iridates and $\alpha$-RuCl$_3$, 
the magnetic ion and the 
neighboring anions form an edge-shared octahedron, 
and five electrons are occupied in the $t_{2g}$ manifold with the $4d^5/5d^5$ electron configurations.
The higher-lying $e_g$ orbitals are neglected. 
For the $t_{2g}$ electrons, one still has to deal with a rather complicated 
multi-band model. One usual approximation is projecting
the multi-band extended Hubbard model 
onto the ${J=1/2}$ spin-orbital-entangled doublets in the strong SOC limit. 
With the perfect octahedral geometries, 
the electron hopping has an accidental SU(2) invariance for the nearest-neighbor sites in 
the ${J=1/2}$ manifold~\cite{ChenBalents2008NaIrO,jackeli2009mottSOC}.  
We proceed to work with a simplified single-band Hubbard model,
$H=  -   \sum_{\langle ij \rangle} t_{1,\alpha\beta}d^\dagger_{i\alpha} d^{}_{j \beta} 
-\sum_{\langle\langle ij \rangle\rangle}  t_{2,\alpha\beta}  d^\dagger_{i\alpha} d^{}_{j \beta} 
+ U \sum_{i} n_{i\uparrow} n_{i\downarrow}$, 
and supplement it with the Kitaev interaction and other understanding. 
Here, $d^\dagger_{i\uparrow,\downarrow}$ ($d_{i\uparrow,\downarrow}$) 
creates (annihilates) one electron at the lattice site $i$ with an effective spin 
${J^z_i=\uparrow,\downarrow}$. 
We assume ${t_{n,\alpha \beta}=t_n \delta_{\alpha \beta}}$ for $n=1,2$. 
This SU(2) invariant Hubbard model yields SU(2) invariant Heisenberg exchange at the leading order, and the anisotropic interactions such as
Kitaev interaction arises from the Hund's coupling, trigonal distortion, SOC and so on.~\cite{jackeli2009mottSOC,ChenBalents2008NaIrO,rau2014generica}

\begin{figure}[t]
    \includegraphics[width=1\linewidth]{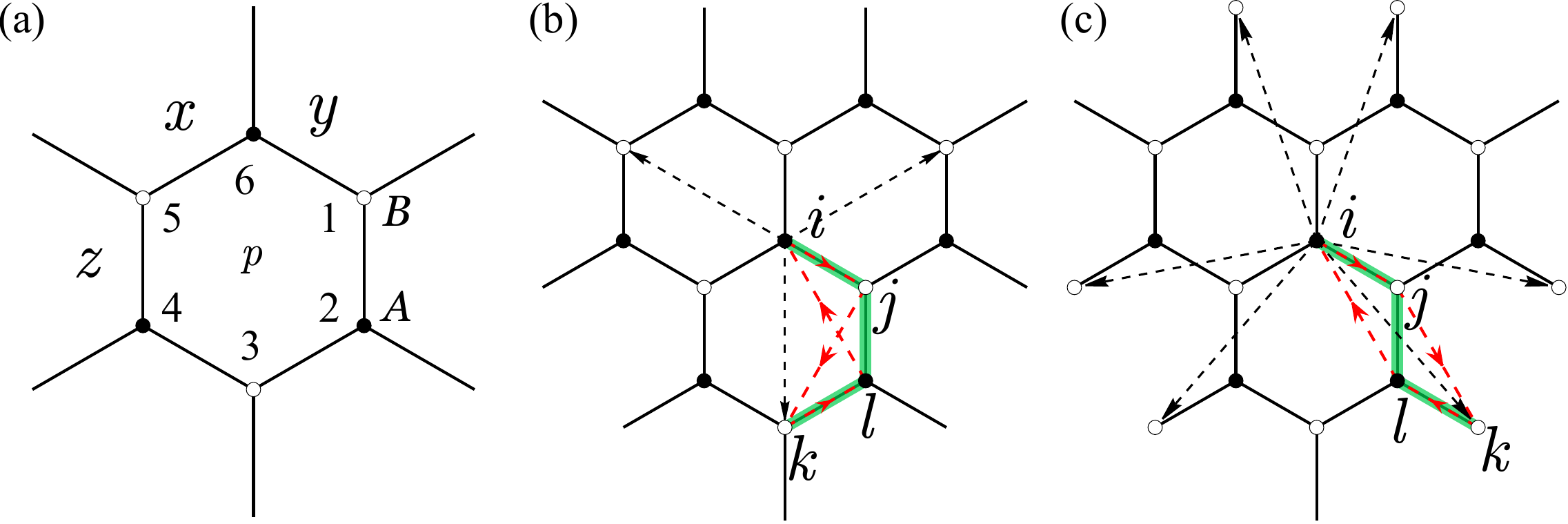}
    \caption{The spin interactions of the extended Kitaev model. 
    (a) The pure Kitaev model where $\alpha\in\{x,y,z\}$ is the kind of the bond $S^{\alpha}_iS^{\alpha}_j$. 
    (b) Trapezoidal ($K_{\text{4t}}$) ring-exchange loops. 
    (c) parallelogram ($K_{\text{4p}}$) ring-exchange loops.
    Red arrows indicate the virtual hopping processes of electrons.}
    \label{fig:Interaction}
\end{figure}

In the weak Mott regime of the system, enhanced charge fluctuations of quasi-itinerant electrons give rise to the extended spin interaction, such as the multiple-spin ring-exchange. 
In this work, we supplement
the Kitaev model with these ring exchanges and 
extract the terms that can be viewed as free Majorana fermions 
coupled to a $\mathbb Z_2$ gauge field~\cite{kitaev2006anyons}. 
The resultant effective model is still soluble~\cite{zhang2019vison, zhang2020kitaevs}. 
We show that this extended Kitaev model
 reveals the competition between different flux confugurations, Majorana spectra, Lifshitz transitions, and dynamical spin responses in Kitaev magnets.

\noindent\emph{Model and Hamiltonian.}---Starting from the 
simplified single-band Hubbard model, 
the ring exchanges emerge as higher-order fluctuations, 
playing an essential role in the weak Mott regime. 
They originate from virtual electron hopping around an $n$-site 
closed loops in a perturbative fashion~\cite{motrunich2005variational, motrunich2006orbital}, 
with a characteristic coupling as 
$    {t_{i_1i_2}t_{i_2i_3}...t_{i_{n-1}i_n}t_{i_ni_1}}/{U^{n-1}}$,
where $t_{ij}$ is the hopping amplitude of the electron from $j$ to $i$ site 
and $U$ is the on-site Coulomb repulsion. 
These terms are suppressed in the strong-coupling limit ($U\gg t$), 
but become important in the weak Mott regime, and can be enhanced by multiple hopping paths~\cite{motrunich2005variational, motrunich2006orbital}. 
At zero field, we retain the leading time-reversal-invariant multi-spin interaction, i.e. 
the four-site ring-exchange,
and have 
\begin{equation}
\label{eq:H_spin}
    \begin{aligned}
        H =& -\sum_{\langle ij\rangle _\alpha} J_{\alpha}S^{\alpha}_i S^{\alpha}_j
        + \sum_{\langle ijkl\rangle} K_{\text{4R}}^{ijkl}\left[ ( \mathbf  S_i\cdot \mathbf  S_j)( \mathbf  S_k\cdot \mathbf  S_l)\right.\\
        &+\left. ( \mathbf S_i\cdot \mathbf  S_l)( \mathbf  S_j\cdot  \mathbf  S_k) -( \mathbf  S_i\cdot \mathbf  S_k)( \mathbf  S_j\cdot  \mathbf  S_l)\right].
    \end{aligned}
\end{equation}
Here $S^\alpha_i$ is the $\alpha$ component of the $S=\frac{1}{2}$ spin operator at site $i$. 
The summation $\Sigma_{\braket{ij}_\alpha}$ runs over the nearest-neighbor $\braket{ij}_\alpha$ bonds, 
where $\alpha\in\{x,y,z\}$ labels the bond type [Fig.~\ref{fig:Interaction}(a)], 
and specifies the corresponding Kitaev interaction $S^\alpha_iS^\alpha_j$ on that bond. 
We take the isotropic Kitaev model with ${J_x=J_y= J_z}$. 
The summation $\sum_{\langle ijkl\rangle}$ runs over the hopping paths on four sites along ${i\rightarrow j\rightarrow k\rightarrow l\rightarrow i}$, 
with $K_{4R}^{ijkl}$ representing the path-dependent exchange interactions. 
We include only the nearest-neighbour (N.N) hopping and the next-nearest-neighbour (N.N.N) hoppings, 
reducing the possible hopping paths to those shown in Fig.~\ref{fig:Interaction}(b)(c).

While the extended Kitaev model is typically solved through Abrikosov fermion mean-field theory, 
we employ the Majorana fermion representation to incorporate the ring exchanges.
To maintain exact solvability and access the low-energy physics, 
we employ the bond-anisotropic nature of the Kitaev interaction $S^\alpha_iS^\alpha_j$. In a 
perturbative spirit, 
we retain only those terms in ring-exchange interactions 
that can be expressed as the products of Kitaev interactions along the N.N. bond paths, 
thereby ensuring an exactly solvable extended Kitaev Hamiltonian as 
\begin{equation}
\label{eq:H_spin_JK3K4}
    \begin{aligned}
        H =H_0+H_{\text{4t}}+H_{\text{4p}}, 
    \end{aligned}
\end{equation}
with
\begin{align}
        H_0&= -\sum_{\langle ij\rangle _\alpha}JS^{\alpha}_iS^{\alpha}_j,\\
    H_{\text{4t}}&=K_{\text{4t}}\sum_{\langle ijlk\rangle _{\alpha \beta \gamma}}S^{\alpha}_i S^{\gamma}_j S^{\alpha}_l S^{\gamma}_k,
    \\
    H_{\text{4p}}&=-K_{\text{4p}}\sum_{\langle ijlk\rangle _{\alpha \beta \alpha}} S^{\alpha}_i S^{\gamma}_j S^{\gamma}_l S^{\alpha}_k,
\end{align}
where $H_0$ denotes the isotropic honeycomb Kitaev model. 
The summation in $H_{\text{4t}}$($H_{\text{4p}}$) runs over paths $i\to j\to l\to k$ consist of three bonds 
$\langle ij\rangle _\alpha$, $\langle jl\rangle _\beta$ and $\langle lk\rangle_\gamma$ ($\braket{lk}_\alpha$) (see Fig.~\ref{fig:Interaction}). 
The four-site ring-exchange interaction $K_{\text{4R}}^{ijkl}$ 
gives rise to the two couplings $K_{\text{4t}}$ and $K_{\text{4p}}$. 
Both amplitudes scale as $O({t^4}/{U^3})$.
The apparent different exchange paths and especially the different response 
to the external magnetic flux allow us to treat $K_{\text{4t}}$ and $K_{\text{4p}}$ 
as two independent phenomenological parameters, 
while retaining the weaker constraint ${|K_{\text{4t}}|>|K_{\text{4p}}|}$.

\begin{figure}[t]
    \centering
    \includegraphics[width=0.95\linewidth]{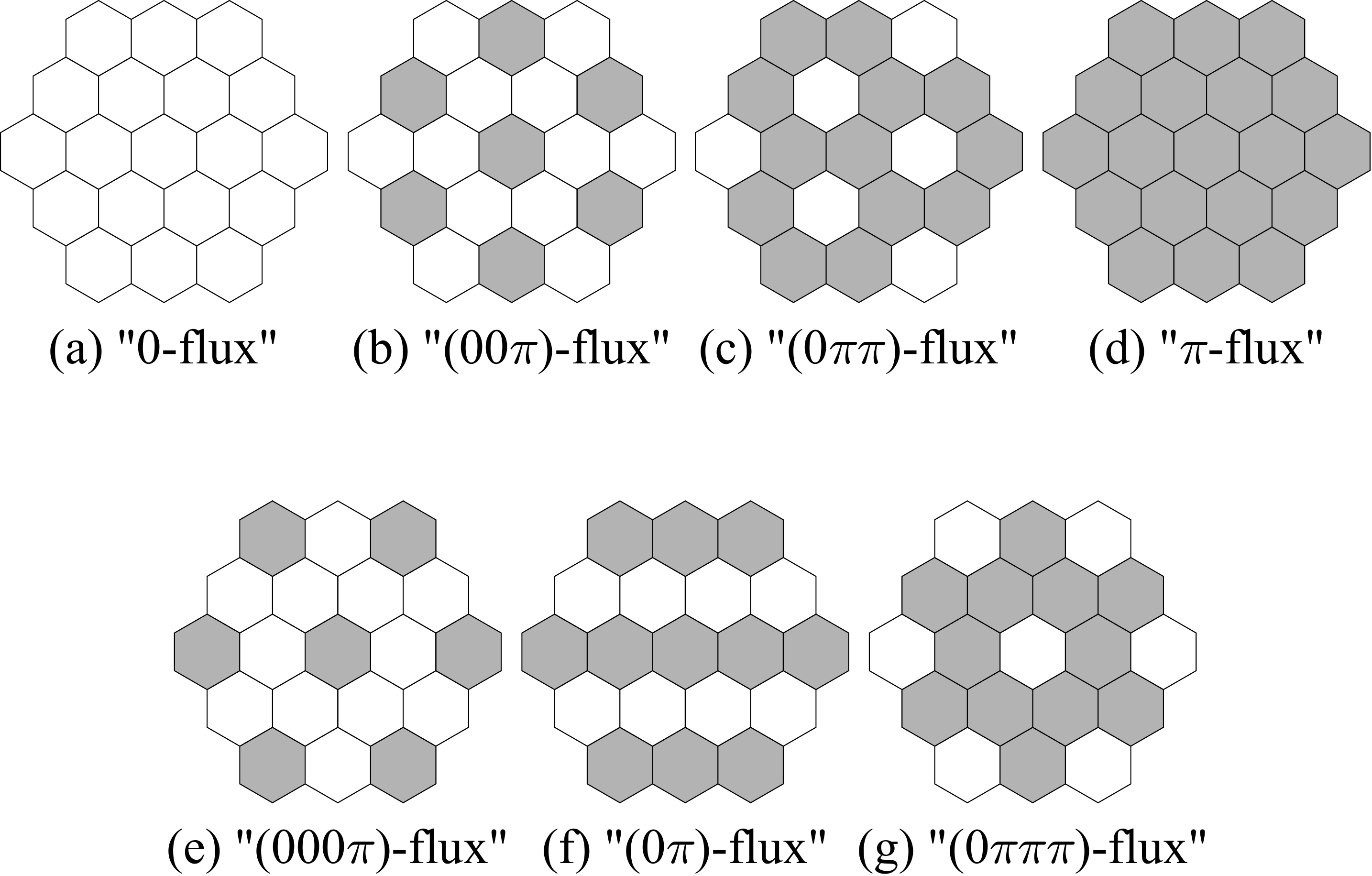}
    \caption{The candidate flux configuration in the variational treatment. 
    The gray (white) plaquette represents a $\pi$ (0) $\mathbb Z_2$ flux with ${W_p=-1}$ 
(${W_p = 1}$).
}
    \label{fig:fluxpattern}
\end{figure}

The exact solvability of Eq.~\eqref{eq:H_spin_JK3K4} becomes transparent 
by representing the spins in the Majorana Fermions $\{b^x_i,b^y_i,b^z_i,c_i\}$
with $S_i^\alpha=\frac{\mathrm{i}}{2}b^\alpha_ic_i$, 
where $\alpha\in\{x,y,z\}$ denotes the spin component and $i$ labels the site index. 
Since all terms in $H$ can be written as products of $S^\alpha_i S^\alpha_j$ 
along the N.N. bond paths, only the matter Majorana fermions $c_i$ at the path 
endpoints survive in the resulting Majorana Hamiltonian. 
This construction preserves the commutation relation between the Hamiltonian $H$ 
and the Wilson loop operator
 $W_p\equiv 64S_1^x S_2^y S_3^z S_4^x S_5^y S_6^z$ defined on each 
hexagon plaquette (see Fig.~\ref{fig:Interaction}), 
thereby rendering the $\mathbb{Z}_2$ flux static. 
The Majorana fermion representation yields a Hamiltonian describing 
free matter fermions $c_i$ coupled to a $\mathbb{Z}_2$ gauge field $u^\alpha_{ij}$
\begin{equation}
\begin{aligned}
    H=&\frac{\mathrm{i}}{4}\sum_{\braket{ ij}_\alpha }Ju^\alpha_{ij}c_ic_j
   -\frac{\mathrm{i}}{16}K_{\text{4t}}\sum_{\langle ijlk\rangle _{\alpha \beta \gamma}}u^\alpha_{ij}u^\beta_{jl}u^\gamma_{lk}c_ic_k\\
    &-\frac{\mathrm{i}}{16}K_{\text{4p}}\sum_{\langle ijlk\rangle _{\alpha \beta \alpha}}u^\alpha_{ij}u^\beta_{jl}u^\alpha_{lk}c_ic_k.
    \label{eq:H_maj_ring34}
\end{aligned}
\end{equation}
Here ${u^\alpha_{ij}\equiv ib_i^\alpha b_j^\alpha\in\{\pm1\}}$ 
is the $\mathbb Z_2$ gauge field defined on the N.N. bond $\braket{ij}_\alpha$.
To label the static $\mathbb{Z}_2$ fluxes,
the Wilson loop can be expressed as 
$W_p=u_{12}^z u_{32}^x u_{34}^y u_{54}^z u_{56}^x u_{16}^y= \pm 1$. 
The hexagonal plaquette with ${W_p=-1}$ is defined as hosting a $\mathbb{Z}_2$ flux. 
Conversely, ${W_p = 1}$ signifies no flux. 
For a given flux sector $\{W_p\}$, 
$H$ is quadratic in the matter Majorana fermions $c_i$. 
The spectrum of the free fermions can then be obtained 
by standard diagonalization of the quadratic Majorana Hamiltonian.
Based on this formulation, we next examine the possible ground-state $\mathbb{Z}_2$ 
gauge flux configurations and the corresponding Majorana spectra 
of the extended Kitaev model.

\noindent\emph{Flux configuration phase diagram.}---The ring exchanges 
invalidate the direct application of Lieb's theorem 
and allow the extended Kitaev model to support a much richer structure of 
the ground-state 
$\mathbb{Z}_2$ gauge fields. 
Previous studies have shown that the competition between the N.N. and further-neighbor Majorana hopping can stabilize not only the 0-flux and uniform $\pi$-flux configuration, but also fractional-flux configurations forming vison crystals.~\cite{zhang2019vison,zhang2020kitaevs} 
This provides a useful motivation for comparing different static $\mathbb{Z}_2$ 
gauge backgrounds as candidate ground-state flux sectors in extended Kitaev models.

To determine the ground state of $H$ in Eq.~\eqref{eq:H_maj_ring34}, 
we compare the ground state energies of different static $\mathbb Z_2$ 
flux configurations $\{W_p\}$ within a variational scheme. 
Following previous studies~\cite{zhang2019vison}, 
we consider seven representative flux configurations, 
including the `0-flux', `$\pi$-flux', `$(0\pi)$-flux', `$(00\pi)$-flux', 
`$(0\pi\pi)$-flux', `$(000\pi)$-flux', and `$(0\pi\pi\pi)$-flux' configurations
(see Fig.~\ref{fig:fluxpattern}). 
For each flux configuration, the energy is obtained 
by diagonalizing the free matter Majorana Hamiltonian 
in Eq.~\eqref{eq:H_maj_ring34}~\ref{App:diag}. 
We use the Kitaev coupling as the energy scale 
and set ${J=\pm 1}$ for the ferromagnetic and antiferromagnetic Kitaev couplings, 
respectively.

\begin{figure}[tb]
    \centering
    \includegraphics[width=\linewidth]{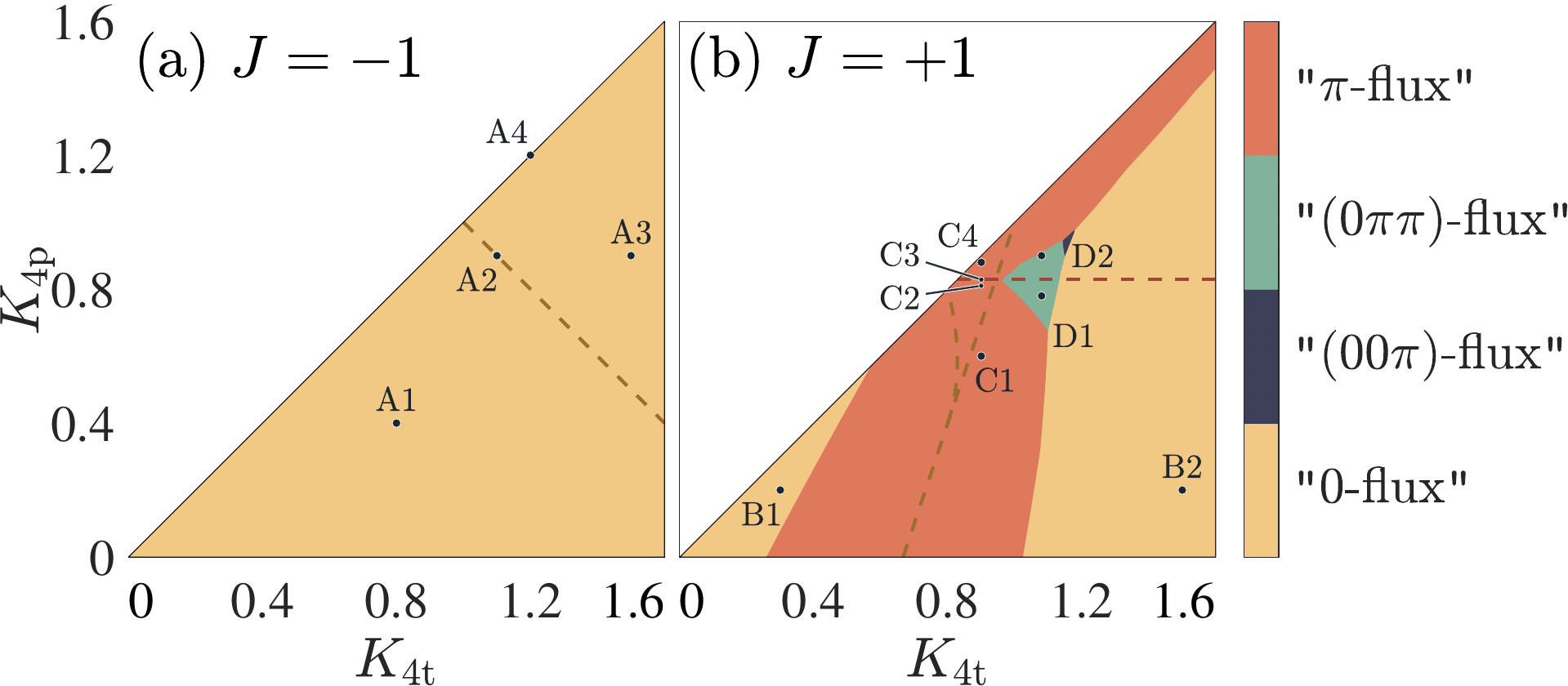}
    \caption{The flux configuration phase diagram of the extended Kitaev model in the (a) antiferromagnetic and (b) ferromagnetic range. 
    Different flux configurations are represented by different colors. 
    The calculation is restricted in ${|K_{\text{4t}}| > |K_{\text{4p}}|}$. 
    The dashed line corresponds to the Lifshitz transition critical line 
    in `0-flux' phase (yellow) and `$\pi$-flux' phase (orange).}
    \label{fig:Phase Diagram}
\end{figure}

\begin{figure*}[htb]
    \centering
    \includegraphics[width=0.9\linewidth]{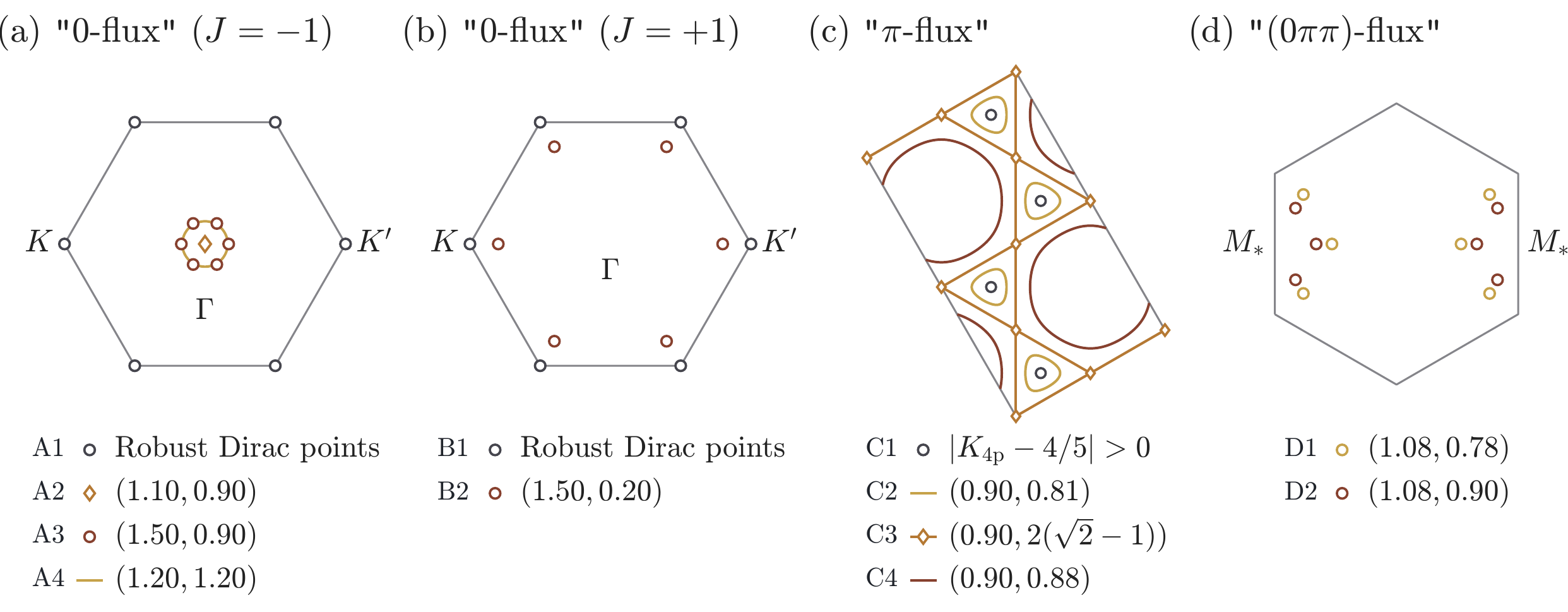}
    \caption{Fermi surface manifolds of the gapless phases, including the (a) `0-flux' 
    phase in the antiferromagnetic Kitaev regime, and the (b) `0-flux', (c) `$\pi$-flux', 
    and (d) `$(0\pi\pi)$-flux' phases in the ferromagnetic Kitaev regime. 
    The circles, diamonds, and solid lines denote conventional Dirac points, 
    cubic band-touching points, and nodal lines, respectively. 
    The gauge convention and the choice of the first Brillouin zone are given in Appendix.}
    \label{fig:Fermi Manifold}
\end{figure*}

The flux configuration phase diagram is shown in Fig.~\ref{fig:Phase Diagram}. 
The boundaries separating these flux phases are all first-order phase transitions.
For the antiferromagnetic Kitaev case, the `0-flux' phase 
occupies the entire parameter range considered here. 
For the ferromagnetic Kitaev case, the `$\pi$-flux' phase 
spans a broad region at the intermediate $K_{\text{4t}}$, 
separating the `0-flux' phase into the low-$K_{\text{4t}}$ 
and high-$K_{\text{4t}}$ regimes. The `$(00\pi)$-flux' and `$(0\pi\pi)$-flux' phases 
intervene in the intermediate region between the `0-flux' and `$\pi$-flux' phases.

\noindent\emph{Majorana Fermi surface structures.}---Distinct flux configurations 
exhibit distinct Fermi surface structures for the Majorana fermions, 
reflecting different low-energy physics of the Majorana fermions. 
Below we outline the Majorana Fermi surface structures associated 
with each flux configuration. 

\begin{itemize}[leftmargin=*]

\item `0-flux' (Antiferromagnetic Kitaev): 
In the antiferromagnetic Kitaev regime, the `0-flux'  
state exhibits two distinct Fermi-manifold regimes. 
At smaller $K_{\text{4t}}$ and $K_{\text{4p}}$'s, 
only the persistent Dirac points at the $K$ points are present, 
protected by time-reversal symmetry. 
Upon reaching the critical condition ${2-K_{\text{4t}}-K_{\text{4p}}=0}$, 
the bands touch at $\Gamma$, marking a Lifshitz transition. 
Beyond this transition, six additional symmetry-related Dirac points 
emerge around $\Gamma$ and move continuously along the symmetry-related 
$\Gamma$--$K$ directions as the interaction strengths increase. 
When the interaction parameters satisfy ${K_{\text{4t}}=K_{\text{4p}}}$, 
these six Dirac points are further connected to form a nodal line.

\item `0-flux' (Ferromagnetic Kitaev): In the ferromagnetic Kitaev regime, 
the `$\pi$-flux' phase separates the `0-flux' state into two disconnected 
regions with different low-energy Majorana fermion band structures. 
The low-$K_{\text{4t}}$ region contains only the persistent Dirac points at the $K$ points, 
while six additional Dirac points appear 
along the symmetry-related $K$--$\Gamma$ lines in the large-$K_{\text{4t}}$ region. 
Within the 0-flux sector, these two structures are connected 
by a Lifshitz transition along ${-3K_{\text{4t}}+K_{\text{4p}}+2=0}$. 
However, the critical line lies inside the `$\pi$-flux' region 
and is thus not realized in the ground-state phase diagram.

\item `$\pi$-flux': As reported in previous studies~\cite{zhang2019vison}, 
the contributions from $K_{\text{4t}}$ cancel in the `$\pi$-flux' state, 
leaving the Majorana spectrum dependent only on $K_{\text{4p}}$. 
In the low-$K_{\text{4p}}$ regime, four Dirac points are present 
within the reduced Brillouin zone. At larger $K_{\text{4p}}$, 
these Dirac points evolve into nodal lines, which further merge 
and reconnect as $K_{\text{4p}}$ increases.

\item vison crystal: Along the Lifshitz transition line of the `$\pi$-flux' state, 
two vison crystal states, the `$(0\pi\pi)$-flux' state and `$(00\pi)$-flux' state, emerge. 
The `$(0\pi\pi)$-flux' state hosts six moving Dirac points 
symmetrically distributed around the $M^*$ point.
By contrast, the `$(00\pi)$-flux' state 
exhibits a gapped Majorana spectrum.

\end{itemize}

A recurring feature of the phase diagram is that more complex flux configurations, 
such as the `$\pi$-flux' and vison crystal states, tend to emerge near the Lifshitz 
transitions of simpler flux configurations, such as the `0-flux' state and `$\pi$-flux' state. 
At the Lifshitz critical point, higher-order band-touching structures, 
including the quadratic band-touching points, the semi-Dirac points, and 
the cubic band-touching points, enlarge the near-zero-energy region 
in the momentum space and thereby raise the ground-state energy 
of the corresponding flux sector 
by increasing the kinetic energy of the Majorana fermions. 
Within the exactly solvable framework, this energetic disadvantage can allow competing, 
more complex flux configurations to become favoured in the variational comparison. 
In this sense, Lifshitz criticality can destabilize the original flux 
configuration and facilitate the emergence of more complex flux structures. 
This effect is essentially the example of the matter-gauge coupling where the 
matter field modifies the gauge sector by generating the gauge fluxes 
in order to optimize its kinetic energy, and this aspect
was recently summarized and discussed in Ref.~\cite{pan2025DiracSpinLiquid}.

\noindent\emph{SC-RIXS response.}---To investigate the experimental signatures associated with different flux configurations, we calculate the spin-conserving resonant inelastic x-ray scattering (SC-RIXS) intensity, $I_0(\omega,\mathbf{q}) = \sum_m |A_0(m,\mathbf{q})|^2 \delta(\omega - E_m)$, where $\omega$ and $\mathbf{q}$ denote the energy and momentum transfers, respectively, and the sum runs over final eigenstates $\ket{m}$ with excitation energies $E_m$ relative to the ground state $\ket{0}$. 
The corresponding scattering amplitude takes the form~\cite{Halasz2016Rixs}
$A_0(m,\mathbf{q})=-i\sum_{\mathbf{r}}\int_0^\infty dt\, e^{-\Gamma t+i\Omega t+i\mathbf{q}\cdot\mathbf{r}}\bra{m}e^{-it\tilde H(\mathbf{r})}\ket{0}$.
Here, $\Gamma$ denotes the inverse lifetime of the intermediate core-hole state, $\Omega$ represents the incident-photon detuning from resonance, and $\tilde{H}(\mathbf{r})$ is the extended Kitaev Hamiltonian with a single vacancy at site $\mathbf{r}$.

\begin{figure*}[htb]
    \centering
    \includegraphics[width=0.9\linewidth]{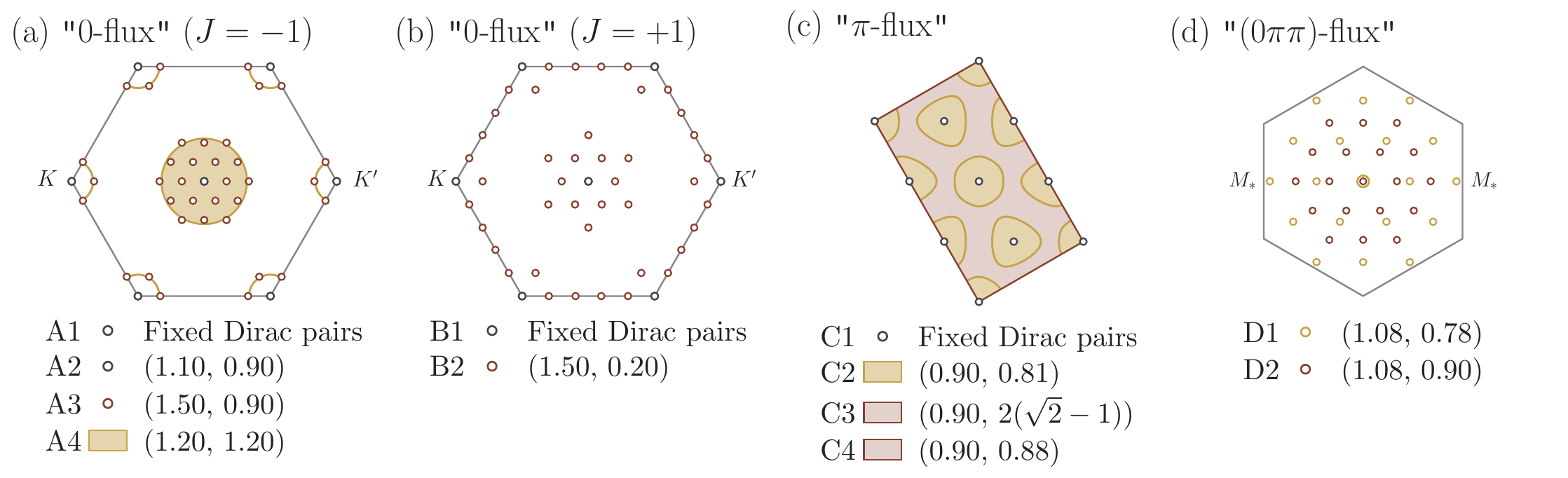}
    \caption{SC-RIXS spectra in the near-zero transfer energy regime probe pairs of Majorana fermions on the Fermi surface. Excitations involving only Dirac-point states produce point-like signals, whereas those involving one/two fermions on the nodal line produce line/surface-like signals.}
    \label{fig:SC-RIXS}
\end{figure*}

The fast-collision approximation is applicable when the inverse core-hole lifetime $\Gamma$ is much larger than the characteristic energy scales of the Kitaev interaction ~\cite{Halasz2016Rixs,kim2017RIXS}. Within this approximation, the inelastic contribution to the scattering amplitude reduces to
$A_0(m,\mathbf{q})=\frac{1}{(\Omega+i\Gamma)^2}\sum_{\mathbf{r}} e^{i\mathbf{q\cdot r}}\bra{m}\tilde H(\mathbf{r})\ket{0}$. 

The inclusion of four-site ring-exchange interactions renders the intermediate-state Hamiltonian $\tilde{H}(\mathbf{r})$ more intricate, while the diverse $\mathbb{Z}_2$ flux configurations further complicate the analytical evaluation. We therefore generalize the formalism of Hal\'asz \textit{et al.}~\cite{Halasz2016Rixs} (see Appendix~\ref{App:SC-RIXS formalism}) to compute the SC-RIXS response of the extended Kitaev model. Exploiting the gauge-field periodicity for each flux configuration, the SC-RIXS amplitude takes the form
\begin{equation}
\label{eq:sc-rixs}
\begin{aligned}
 &A_0(m,\mathbf q)=\frac{-i}{(\Omega+i\Gamma)^2}
    \sum_{\lambda_r}\!\sum_{P:\,\mathbf r\in S_P}L_P\\
 &\quad\times\int_{\rm BZ}\!\frac{d^2q_m}{(2\pi)^2}\,
    e^{i\mathbf q\cdot(\boldsymbol\lambda_r-\Delta\mathbf s_n)
       +i\mathbf q_m\cdot(\Delta\mathbf s_m-\Delta\mathbf s_n)}\\
 &\quad\times\bra{m}c_{\mathbf q_m,\lambda_m}
                    c_{-\mathbf q-\mathbf q_m,\lambda_n}\ket{0}.
\end{aligned}
\end{equation}
Here, $\boldsymbol{\lambda}_r$ denotes the sublattice of the vacancy within the gauge supercell, while $P$ and $L_P$ represent the path and effective strength of each Majorana interaction interrupted by the vacancy. Each interaction creates a pair of matter Majorana fermions at the two endpoints of its path, whose sublattice indices and relative supercell Bravais-lattice displacements are denoted by $\lambda_m, \lambda_n$ and $\Delta\mathbf{s}_m, \Delta\mathbf{s}_n$, respectively. After Fourier transformation, $c_{\mathbf{q}_m,\lambda_m}c_{-\mathbf{q}-\mathbf{q}_m,\lambda_n}$ represents the resulting matter Majorana pair whose total momentum equals the momentum transfer $\mathbf{q}$, and $e^{i\mathbf{q}\cdot(\boldsymbol{\lambda}_r-\Delta\mathbf{s}_n)+i\mathbf{q}_m\cdot(\Delta\mathbf{s}_m-\Delta\mathbf{s}_n)}$ is the corresponding path-dependent phase factor (see Appendix~\ref{App:SC-RIXS formalism} for details).

In principle, SC-RIXS can provide information about the spectral properties of the system over a broad energy range. In the near-zero energy-transfer regime, the SC-RIXS spectrum probes pairs of matter Majorana fermions on the Fermi surface, thereby revealing its underlying structure, as shown in Fig.~\ref{fig:SC-RIXS}. 

Generically, a pair of Dirac points manifests as a localized signal in a point-like momentum-space neighborhood $\mathcal{P}$ of the low-energy SC-RIXS spectrum. Its locally integrated intensity, $S(\omega)\equiv\int_{\mathcal{P}}\frac{d^2q}{(2\pi)^2}\,I_0(\omega,\mathbf q)$, scales as $\omega^3$. However, in the weak ring-exchange regime connected to the pure Kitaev limit (e.g., parameter points A1 and B1), leading-order extinction suppresses this scaling to $\omega^5$. Stronger ring-exchange interactions lift this extinction and restore the $\omega^3$ scaling. We find that this extinction originates from destructive interference among the SC-RIXS amplitudes contributed by $C_3$-symmetric interaction paths. Detailed derivations of the low-energy SC-RIXS distribution, intensity scaling, and $C_3$-symmetry-enforced extinction are provided in Appendices~\ref{App:SC-RIXS scaling} and~\ref{App:SC-RIXS extinction}.

\noindent\emph{Discussion.}---In this Letter, we have explored the weak Mott insulating regime of $4d$ and $5d$ Kitaev magnets, where enhanced charge fluctuations generate substantial four-site ring-exchange interactions. Within an exactly solvable extended Kitaev framework, the competition between different ring-exchange processes stabilizes unconventional $\mathbb{Z}_2$ flux configurations, including the $\pi$-flux state and vison crystals that host rich Majorana Fermi manifolds such as multiple Dirac points and nodal lines. Interestingly, the emergence of complex flux sectors is closely tied to the Lifshitz criticality of simpler flux states, demonstrating how matter-gauge coupling relieves the kinetic energy penalty of high-order band touchings.

Our theoretical findings suggest clear, complementary experimental signatures across spectroscopic and thermodynamic probes. Unlike inelastic neutron scattering (INS), 
which excites gapped $\mathbb{Z}_2$ vison pairs alongside Majorana fermions 
and thus obscures the momentum-space structure of the low-energy continuum, 
spin-conserving RIXS creates a transient non-magnetic vacancy 
that leaves the static $\mathbb{Z}_2$ flux sector intact. 
Consequently, low-energy SC-RIXS directly maps out the emergent Majorana Fermi surfaces, distinguishing isolated Dirac cones
from nodal lines, 
while exhibiting a hallmark crossover in momentum-integrated intensity 
due to the lifting of destructive interference. 
Meanwhile, INS measurements of the dynamic spin structure factor 
remain essential for detecting the shifts in the vison gap 
and the Brillouin-zone folding of the two-Majorana continuum across flux transitions. Thermodynamics provides further corroboration. 
The proliferation of Dirac cones and the formation of nodal lines 
enhance the low-energy density of states, 
which would manifest as an anomalous enhancement of 
the low-temperature specific heat 
(e.g., crossing over from $C_v \propto T^2$ to $C_v \propto T$).

Furthermore, it is important to admit the perturbative nature of our treatment  
and consider the potential non-perturbative effects in reality.  
First, our solvable Hamiltonian retains only the bond-anisotropic components 
of the ring exchange that commute with the plaquette flux operators. 
In actual compounds, non-solvable terms, such as Heisenberg, $\Gamma$, and generic multi-spin exchanges, introduce vison dynamics and four-Majorana interactions. 
Near the Lifshitz transitions where higher-order band touchings or nodal lines 
strongly enhance the low-energy density of states, these residual interactions 
can become relevant. 
Rather than merely inducing a first-order transition to another static flux sector, 
strong correlation effects at the Lifshitz criticality could drive Fermi-surface instabilities, such as spontaneous time-reversal symmetry breaking into a chiral spin liquid or the condensation of visons into conventional long-range magnetic orders (e.g., zigzag or incommensurate orders) commonly observed in Kitaev candidates at zero field, 
or even fractionalized ordered state where topological order coexists with conventional order. Finally, as a system is tuned even closer to the Mott transition where $t/U$ is no longer small, the perturbative expansion breaks down entirely, and charge fluctuations will eventually melt the local moments into a correlated metallic state. The appearance of 
exotic Mott state would influence the nature of Mott transition and 
possible proximate metals or superconductors.

Recent experiments have demonstrated promising routes to access this weak Mott regime 
by tuning the charge gap. For instance, scanning tunneling microscopy 
measurements on monolayer $\alpha\text{-RuCl}_3$ grown on graphite reveal a markedly reduced Mott gap compared to bulk flakes, while substrate screening and strain can simultaneously modulate the effective exchange couplings~\cite{yue2025mott,yang2023magnetic}. 
Applying hydrostatic pressure, electrostatic gating, or substrate engineering in $4d$/$5d$ honeycomb magnets thus offers a viable platform to enhance ring-exchange physics and test the interplay between Majorana Fermi-surface reconstructions and competing instabilities

\noindent\emph{Acknowledgments.}---This work was supported by the Quantum Science
and Technology–National Science and Technology Major Project (Grant No. 2025ZD0300500), 
the NSFC 
(Grant No. 92565110 and 12574061),
and the BJNSF (Grant No. F261004).

\bibstyle{apsrev-nourl}
\bibliography{reference}

\appendix
\setcounter{secnumdepth}{2}

\makeatletter
\renewcommand{\p@subsection}{}
\makeatother
\section{Diagonalization of free Majorana Hamiltonian}
\label{App:diag}
\setcounter{equation}{0}
\renewcommand{\theequation}{A.\arabic{equation}}
\renewcommand{\thesubsection}{\thesection.\arabic{subsection}}

\subsection{Diagonalization in real space}
The general form of the free Majorana Hamiltonian in real space can be written as
\begin{equation}
    \tilde H=\frac{i}{4}\sum_{ij}A_{ij}c_ic_j=\frac{1}{4}c^TiAc,
    \label{eq:free_Maj}
\end{equation}
where $c=\{c_1,c_2,...c_{2N}\}^T$ is the Majorana fermion vector and $A_{ij}=-A_{ji}$ is a real skew-symmetric matrix. This Majorana Hamiltonian can be diagonalized in the form of
\begin{equation}\label{eq:diag_real}
\begin{aligned}
       \tilde H&=\frac{1}{4}c^{T}iA c=\frac{1}{2}(c^{T}\frac{1}{\sqrt{2}}U)\Lambda(\frac{1}{\sqrt{2}}
U^{\dagger} c)\\
&=\frac{1}{2}d^\dagger\Lambda d.
\end{aligned}
\end{equation}
Here $\Lambda\equiv\text{Diag}[\epsilon_1,-\epsilon_1,\epsilon_2,-\epsilon_2,....,\epsilon_N,-\epsilon_N]$ is a $2N\times 2N$ diagonal matrix whose elements correspond to the eigenvalues of the Hermitian matrix $iA$. $U$ is a unitary eigenvector matrix of $iA$ satisfying $ UU^\dagger=I$ and $iAU=U\Lambda$. $d=\frac{1}{\sqrt{2}}U^\dagger c=[d_1',d_1'',d_2',d_2'',... ,d_N',d_N'']^T$ is the vector of the Dirac fermions.

$\Lambda$ reveals that the energy spectrum of $iA$ is symmetric about zero energy, which arises from the real antisymmetric nature of $A$. This property simultaneously indicates that the Dirac fermion operators $d_m'$ and $d_m''$ corresponding to opposite energy $\pm\epsilon_m$ are actually the creation and annihilation operators of the same eigen excitation of the Majorana Fermions, satisfying
\begin{equation}
    d_m'=d_m''^{\dagger}.
\end{equation}
Assuming $\epsilon_m>0,\forall m$, so $d_{m}'\equiv d_{m},d_m''=d_{m}'^{\dagger}\equiv d_{m}^{\dagger}$. Then the Hamiltonian can be written as
\begin{equation}
\begin{aligned}
	\tilde H & =\frac{1}{2}d^\dagger\Lambda d=\frac{1}{2}\sum_{m=1}^{N}\varepsilon_{m}(d^{\dagger}_{m}d_{m}-d_{m}d^{\dagger}_{m}) \\
	        & =\sum_{m}\varepsilon_{m}(d^{\dagger}_{m}d_{m}-\frac{1}{2}).
\end{aligned}
\end{equation}
So the ground state energy will be 
\begin{equation}
    E_0=-\frac{1}{2}\sum_{m=1}^N\epsilon_m.
\end{equation}
To conclude, for any free Majorana Hamiltonian in the form of Eq~\eqref{eq:free_Maj}, we can diagonalize $iA$ and select its positive eigenvalues as the physical excitation spectrum. The sum of all positive energy eigenvalues multiplied by $-1/2$ gives the ground state energy $E_0$.

\subsection{Diagonalization in reciprocal space}
\begin{figure*}[htb]
    \centering
    \includegraphics[width=0.9\linewidth]{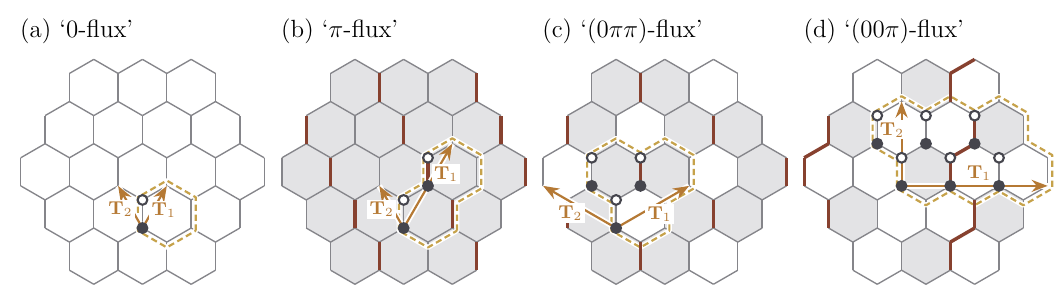}
    \caption{Gauge field choice of surviving flux configuration. The filled/open circle denotes the A/B sublattice of the selected supercell. $T_1$ and $T_2$ are the supercell translation vectors. The red bonds indicate the Z2 gauge-field flipped relative to the `0-flux' configuration. Ordinary periodic boundary conditions are imposed on all gauge-field configurations.}
    \label{fig:gauge field}
\end{figure*}

Due to the periodic translational symmetry of the $\mathbb Z_2$ gauge field $\{u^\alpha_{ij}\}$ in the extended Kitaev model, we can study these models in reciprocal space. For a supercell with $2n$ lattice sites, the matter Majorana fermions can be labeled as $c_{i,\lambda}\equiv c_{i,(\mu,\nu)}$ where $i$ is the index of the supercell, $\lambda\equiv (\mu,\nu)$ is the index of the sublattices of the superlattice. $\nu\in\{1,..,n\}$ labels the specific honeycomb unit cell in the Majorana supercell and $\mu\in\{A, B\}$ labels the $A, B$ sites within the original honeycomb unit cell in Fig.~\ref{fig:Interaction}(a). Fig.~\ref{fig:gauge field} illustrates the supercells, translation vectors, and corresponding gauge-field configurations adapted for each flux configuration considered in this work.

Through Fourier transform of $c_{i,\lambda}$, the momumtum space complex fermions can be defined as
\begin{equation}
    c_{\mathbf q,\lambda}\equiv \frac{1}{\sqrt{2N}} \sum_{n}c_{i,\lambda}e^{-i\mathbf{q}\cdot \mathbf{R_i}},
\end{equation}
where $N$ is the number of the supercells. This definition ensures that $c_{\mathbf q,\lambda}$ is a Dirac fermion, satisfying $\{c_{\mathbf q,\lambda},c_{\mathbf q',\lambda'}^\dagger\}=\delta_{\mathbf q-\mathbf q'}\delta_{\lambda,\lambda'}$. What's more, $c_{-\mathbf q,\lambda}=c_{\mathbf q,\lambda}^\dagger$.

For the Majorana Hamiltonian in real space as Eq.~\eqref{eq:free_Maj}, the Hamiltonian can be written in reciprocal space as
\begin{equation}\label{eq:recp_Maj}
    \tilde H=\frac{1}{2}\sum_{\mathbf q}^{\textbf{BZ}}\psi^\dagger_{\mathbf q}H(\mathbf q)\psi_\mathbf{q}.
\end{equation}
where $\psi_{\mathbf q}$ is a $2n$-component vector 
\begin{equation}
    \psi_\mathbf q\equiv[c_{\mathbf q,(A,1)},...,c_{\mathbf q,(A,n)},c_{\mathbf q,(B,1)},...,c_{\mathbf q,(B,n)}]^T.
\end{equation}
The $2n\times 2n$ Hermitian matrix $H(\mathbf q)$ is defined as
\begin{equation} 
    \begin{aligned}
	 H_{\lambda,\lambda'}(\mathbf q)&=i\sum_{j}A_{i,\lambda;j,\lambda'}e^{-i\mathbf{q}\cdot (\mathbf{R}_i-\mathbf{R}_j)} \\
	                   & =i\sum_{j}A_{0,\lambda;j,\lambda'}e^{i\mathbf{q}\cdot \mathbf{R}_j}.
\end{aligned}
\end{equation}
Diagonalizing $H(\mathbf q)$ on each $\mathbf q$ within the Brillouin zone gives the Majorana bands as
\begin{equation}
    \tilde H=\frac{1}{2}\sum_{\mathbf q}^{\textbf{BZ}}\psi^\dagger_\mathbf qU_{\mathbf q}\Lambda(\mathbf q)U^\dagger_{\mathbf q}\psi_\mathbf q,
\end{equation}
here $\Lambda(\mathbf q)=\text{Diag}[\epsilon_{-n,\mathbf q},...,\epsilon_{-1,\mathbf q},...,\epsilon_{1,\mathbf q},...,\epsilon_{n,\mathbf q}]$ is a diagonal matrix of the $2n$ Majorana bands, and $U_\mathbf qU_\mathbf q^\dagger=I$.

Due to the real skew-symmetric nature of $A$, $H(\mathbf q)$ exhibits an intrinsic antiunitary particle-hole symmetry $H(-\mathbf q)=-H^*(\mathbf q)$, so the energy spectrums on $\pm \mathbf q$ satisfies $\epsilon_{-l,-\mathbf q}=-\epsilon_{l,\mathbf q},\forall l=\pm1,...\pm n$.
On the other hand, since $\psi_{-\mathbf q,\lambda}=\psi_{\mathbf q,\lambda}^\dagger$ by definition, there is a redundancy between the eigenstates of $\epsilon_{\pm q,\pm n}$ as
\begin{equation}
    \psi_{-\mathbf q,-m}=\psi_{\mathbf q,m}^\dagger,\forall m=\pm 1,...,\pm n.
\end{equation}
So only the positive Majorana bands are physical eigen excitations of the matter Majorana Hamiltonian. 

Since the Majorana Hamiltonians of the `0-flux', `$\pi$-flux', `$(00\pi)$-flux' and `$(0\pi\pi)$-flux' all possess the inversion symmetry~\cite{zhang2020kitaevs} , which yields
\begin{equation}
    PH(\mathbf q)P^T=H(-\mathbf q),
\end{equation}
where $P$ is a signed permutation matrix whose form depends on the specific flux pattern. So the Majorana bands satisfy $\epsilon_{m,\mathbf q}=\epsilon_{m,-\mathbf q}$. Considering the particle-hole symmetry, we can get 
\begin{equation}
    \epsilon_{m,\mathbf q}=-\epsilon_{-m,\mathbf q}=-\epsilon_{-m,-\mathbf q }.
\end{equation}
All the Majorana bands in this manuscript are symmetric about zero energy.

\section{SC-RIXS response of the extended Kitaev model}
\label{App:SC-RIXS}
\setcounter{equation}{0}
\renewcommand{\theequation}{B.\arabic{equation}}
\renewcommand{\thesubsection}{\thesection.\arabic{subsection}}

\subsection{Formalism}
\label{App:SC-RIXS formalism}
The RIXS intensity reduces to the \emph{spin-conserving (SC) channel} in a scattering geometry with parallel incident and scattered photon polarizations ($\boldsymbol{\epsilon}' \parallel \boldsymbol{\epsilon}$), where all spin-flip contributions vanish:
\begin{equation}
  I_0(\omega, \mathbf{q}) = \sum_m |A_0(m, \mathbf{q})|^2 \delta(\omega - E_m),
\label{eq:app sc-rixs intensity}
\end{equation}
where $\omega$ and $\mathbf{q} \equiv \mathbf{Q} - \mathbf{Q}'$ denote the energy and momentum transfers, the sum runs over final eigenstates $m$ with excitation energies $E_m$ relative to the ground state, and $A_0(m, \mathbf{q})$ is the SC scattering amplitude.

Following the formalism of Hal\'asz \textit{et al.}~\cite{Halasz2016Rixs}, the SC scattering amplitude takes the form
\begin{equation}
  A_0(m, \mathbf{q}) \propto \sum_{\mathbf{r}} \int_0^\infty dt\, e^{-\Gamma t + i\Omega t + i\mathbf{q}\cdot\mathbf{r}}
  \bra{m} e^{-it \tilde{H}(\mathbf{r})} \ket{0},
  \label{eq:A0_time}
\end{equation}
where $\ket{0}$ is the ground state, $\ket{m}$ is the final eigenstate, the scattering site $\mathbf{r}$ runs over all lattice sites, $\Gamma$ is the inverse core-hole lifetime, $\Omega$ is the incident photon detuning from resonance, and $\tilde{H}(\mathbf{r})$ is the extended Kitaev Hamiltonian with a single vacancy at site $\mathbf{r}$.

Microscopically, this single-vacancy intermediate state arises from a RIXS process in which an incident x-ray photon excites a $2p$ electron into a $5d$ orbital, followed by a $5d$ electron filling the resulting $2p$ core hole. The process is described as follows:
\begin{equation}
    2p^65d^5\to2p^55d^6\to2p^65d^5.
\end{equation}
Upon projection onto the $j_{\mathrm{eff}}=1/2$ manifold, the initial and final $(5d^5)$ configurations are described by a pseudospin-$1/2$ degree of freedom on each lattice site in the Kitaev representation, whereas the intermediate $5d^6$ configuration corresponds to a single vacancy at site $\mathbf{r}$.

In the extended Kitaev model, a vacancy at site $\mathbf{r}$ removes not only the Majorana bilinear terms with an endpoint at $\mathbf{r}$, but also the four-spin ring-exchange terms whose virtual hopping paths pass through $\mathbf{r}$ even when neither endpoint Majorana fermion resides at the vacancy site. To capture this feature accurately in the Majorana representation, we express the intermediate-state Hamiltonian as a sum over the interaction paths $P = \langle ij\rangle_\alpha$, $\langle ijlk\rangle_{\alpha\beta\gamma}$, or $\langle ijlk\rangle_{\alpha\beta\alpha}$:
\begin{equation}
    \tilde{H}(\mathbf{r}) = H - i\sum_{P:\,\mathbf{r}\in S_P} L_P c_{\mathbf{m}_P}c_{\mathbf{n}_P},
\end{equation}
where $P$ labels a nearest-neighbor Kitaev bond or a four-spin ring-exchange path as defined in Eqs.~(3)--(5), $S_P = \{i,j\}$ or $\{i,j,l,k\}$ denotes the set of lattice sites traversed by $P$, and $(\mathbf{m}_P, \mathbf{n}_P) = (i,j)$ or $(i,k)$ specifies the endpoint sites of the corresponding matter Majorana fermions. The coefficient $L_P$ collects the exchange coupling and static $\mathbb{Z}_2$ gauge string along $P$,
\begin{equation}
    L_P = \begin{cases}
    \dfrac{J}{4}u_{ij}^\alpha, & P = \langle ij\rangle_\alpha, \\[8pt]
    -\dfrac{K_{\text{4t}}}{16}u_{ij}^\alpha u_{jl}^\beta u_{lk}^\gamma, & P = \langle ijlk\rangle_{\alpha\beta\gamma}, \\[8pt]
    -\dfrac{K_{\text{4p}}}{16}u_{ij}^\alpha u_{jl}^\beta u_{lk}^\alpha, & P = \langle ijlk\rangle_{\alpha\beta\alpha}.
    \end{cases}
\end{equation}

Owing to the periodicity of the static $\mathbb{Z}_2$ gauge field $\{u_{ij}^\alpha\}$, a Fourier transform reduces the sum over all photon-scattering sites $\mathbf{r}$ in Eq.~\eqref{eq:A0_time} to a finite sum over the sublattices within a supercell, with distinct Majorana bilinear coefficients $L_P$ for different photon-scattering sublattices $\boldsymbol{\lambda}_r$. 
Accordingly, we decompose each site position into a Bravais lattice vector $\mathbf{s}=n_1 T_1 + n_2 T_2$ ($n_1, n_2 \in \mathbb{Z}$) and a sublattice position vector $\boldsymbol{\lambda}$:
\begin{equation}
    \mathbf{m}_P = \mathbf{s}_m + \boldsymbol{\lambda}_m,\quad \mathbf{n}_P = \mathbf{s}_n + \boldsymbol{\lambda}_n,\quad \mathbf{r} = \mathbf{s}_r + \boldsymbol{\lambda}_r.
\end{equation}
Here, the relative Bravais lattice displacements $\Delta\mathbf{s}_m=\mathbf{s}_m-\mathbf{s}_r$ and $\Delta\mathbf{s}_n=\mathbf{s}_n-\mathbf{s}_r$, as well as the sublattice position vectors $\boldsymbol{\lambda}_m$ and $\boldsymbol{\lambda}_n$, are determined solely by the interaction path $P$ and the scattering-site sublattice $\boldsymbol{\lambda}_r$, and are independent of the Bravais lattice vector $\mathbf{s}_r$.

We perform a Fourier transform with respect to the gauge-field periodicity:
\begin{equation}
\label{eq:app inverse transform}
\begin{aligned}
 c_{\mathbf s_m,\lambda_m}
 &=\sqrt{2\mathcal A_{\rm cell}}\int_{\rm BZ}\!
   \frac{d^2q_m}{(2\pi)^2}\,e^{i\mathbf q_m\cdot\mathbf s_m}
   c_{\mathbf q_m,\lambda_m},\\
 c_{\mathbf s_n,\lambda_n}
 &=\sqrt{2\mathcal A_{\rm cell}}\int_{\rm BZ}\!
   \frac{d^2q_n}{(2\pi)^2}\,e^{i\mathbf q_n\cdot\mathbf s_n}
   c_{\mathbf q_n,\lambda_n}.
\end{aligned}
\end{equation}
Here, $c_{\mathbf q,\lambda}$ denotes the Fourier-transformed Majorana operator with wave vector $\mathbf{q}$, $\mathcal A_{\rm cell}=|\mathbf T_1\times\mathbf T_2|$ is the area of a gauge supercell, and $\mathcal A=N\mathcal A_{\rm cell}$ denotes the sample area.

Consequently, the SC-RIXS amplitude can be recast in terms of the momentum transfer, yielding Eq.~\eqref{eq:sc-rixs}:
\begin{equation}
\label{eq:app sc-rixs amplitude}
\begin{aligned}
 &A_0(m,\mathbf q)\\
 &=\frac{-i}{(\Omega+i\Gamma)^2}
   \sum_{\mathbf r}e^{i\mathbf q\cdot\mathbf r}
   \sum_{P:\,\mathbf r\in S_P}L_P\bra{m}c_{\mathbf m_P}c_{\mathbf n_P}\ket{0}\\
 &=\frac{-i}{2(\Omega+i\Gamma)^2}
   \sum_{\lambda_r}e^{i\mathbf q\cdot\boldsymbol\lambda_r}
   \!\sum_{P:\,\mathbf r\in S_P} L_P\\
 &\quad\times\sum_{\mathbf s_r}e^{i\mathbf q\cdot\mathbf s_r}
   \bra{m}c_{\mathbf s_m,\lambda_m}c_{\mathbf s_n,\lambda_n}\ket{0}\\
 &=\frac{-i}{(\Omega+i\Gamma)^2}
   \sum_{\lambda_r}e^{i\mathbf q\cdot\boldsymbol\lambda_r}
   \!\sum_{P:\,\mathbf r\in S_P} L_P\\
 &\quad\times\int_{\rm BZ}\!\frac{d^2q_m}{(2\pi)^2}
   \int_{\rm BZ}\!\frac{d^2q_n}{(2\pi)^2}\,
   \delta_{\rm BZ}(\mathbf q+\mathbf q_m+\mathbf q_n)\\
 &\quad\times e^{i\mathbf q_m\cdot\Delta\mathbf s_m
               +i\mathbf q_n\cdot\Delta\mathbf s_n}
   \bra{m}c_{\mathbf q_m,\lambda_m}c_{\mathbf q_n,\lambda_n}\ket{0}\\
 &=\frac{-i}{(\Omega+i\Gamma)^2}
    \sum_{\lambda_r}\!\sum_{P:\,\mathbf r\in S_P}L_P\\
 &\quad\times\int_{\rm BZ}\!\frac{d^2q_m}{(2\pi)^2}\,
    e^{i\mathbf q\cdot(\boldsymbol\lambda_r-\Delta\mathbf s_n)
       +i\mathbf q_m\cdot(\Delta\mathbf s_m-\Delta\mathbf s_n)}\\
 &\quad\times\bra{m}c_{\mathbf q_m,\lambda_m}
                    c_{-\mathbf q-\mathbf q_m,\lambda_n}\ket{0}.
\end{aligned}
\end{equation}
To evaluate the SC-RIXS intensity in Eq.~\eqref{eq:app sc-rixs intensity}, we express $c_{\mathbf q,\lambda}$ in terms of the creation and annihilation operators of positive-energy quasiparticles using Eqs.~(A.8), (A.10), and (A.11), $c_{\mathbf q,\lambda}=\sum_{\ell=1}^n[(U_{\mathbf q})_{\lambda,\ell}\psi_{\mathbf q,\ell}+(U_{\mathbf q})_{\lambda,-\ell}\psi^\dagger_{-\mathbf q,\ell}]$. Accordingly, the final eigenstates reduce to normalized two-quasiparticle states $\ket{m}=\mathcal A^{-1}\psi^\dagger_{\mathbf k,\ell}\psi^\dagger_{\mathbf p,\ell'}\ket{0}$ with excitation energy $E_m=\epsilon_{\ell,\mathbf k}+\epsilon_{\ell',\mathbf p}$. By fermionic anticommutation,
\begin{equation}
\label{eq:app sc-rixs pair}
\begin{aligned}
 &\bra{m}c_{\mathbf q_m,\lambda_m}c_{-\mathbf q-\mathbf q_m,\lambda_n}\ket{0}\\
 &=\frac{\delta_{\rm BZ}(\mathbf k+\mathbf p-\mathbf q)}{\mathcal A}\\
 &\quad\times\Big[
   \delta_{\rm BZ}(\mathbf q_m+\mathbf k)
   (U_{-\mathbf k})_{\lambda_m,-\ell}
   (U_{-\mathbf p})_{\lambda_n,-\ell'}\\
 &\qquad-\delta_{\rm BZ}(\mathbf q_m+\mathbf p)
   (U_{-\mathbf p})_{\lambda_m,-\ell'}
   (U_{-\mathbf k})_{\lambda_n,-\ell}\Big].
\end{aligned}
\end{equation}
The SC-RIXS intensity then reduces to
\begin{equation}
\label{eq:app sc-rixs bands}
\begin{aligned}
 &I_0(\omega,\mathbf q)
 =\sum_m |A_0(m,\mathbf q)|^2\delta(\omega-E_m)\\
 &=\frac{2\mathcal A}{(\Omega^2+\Gamma^2)^2}
   \int_{\rm BZ}\!\frac{d^2k}{(2\pi)^2}
   \sum_{\ell,\ell'=1}^{n}
   \delta(\omega-\epsilon_{\ell,\mathbf k}
   -\epsilon_{\ell',\mathbf p})\\
 &\quad\times\Bigl\lvert
   \sum_{\lambda_r}\sum_{P:\,\mathbf r\in S_P}L_P\,
   e^{i\mathbf q\cdot\boldsymbol\lambda_r
      -i\mathbf k\cdot\Delta\mathbf s_m
      -i\mathbf p\cdot\Delta\mathbf s_n}\\
 &\qquad\quad\times
   (U_{-\mathbf k})_{\lambda_m,-\ell}
   (U_{-\mathbf p})_{\lambda_n,-\ell'}\Bigr\rvert^2.
\end{aligned}
\end{equation}

The formalism above applies across the entire range of energy transfers. In the limit of near-zero energy transfer ($\omega\to 0^+$), only the contribution from the lowest positive-energy band ($\ell=\ell'=1$) needs to be considered.

\subsection{Low-energy SC-RIXS regions and intensity scaling}
\label{App:SC-RIXS scaling}
When the Fermi-surface structure of the Majorana band spectrum consists of isolated Dirac points (D) and nodal lines (N), the SC-RIXS intensity in the near-zero yet finite energy-transfer regime separates into three channels according to the types of the two excited Majorana fermions:
\begin{equation}
\begin{split}
 I_0(\omega,\mathbf q)
  &=I_0^{\mathrm{D\text{-}D}}(\omega,\mathbf q)
    +I_0^{\mathrm{D\text{-}N}}(\omega,\mathbf q)\\
  &\quad+I_0^{\mathrm{N\text{-}N}}(\omega,\mathbf q),
     \qquad \omega\to0^+ .
\end{split}
\end{equation}
In the remainder of this subsection, we determine the momentum-transfer regions and locally integrated SC-RIXS intensities for three elementary channels: a pair of Dirac points (D--D), a Dirac point paired with a nodal line (D--N), and a pair of nodal lines (N--N). For a general Fermi surface, the total SC-RIXS response is obtained by summing the contributions from all pairs of Fermi-surface features.

We take the D--D channel as an example. For Dirac nodes located at momenta $\mathbf D_a$ and $\mathbf D_b$, their neighborhoods $D_a$ and $D_b$ each host excited modes carrying momenta $\mathbf k\in D_a$ and $\mathbf p\in D_b$, respectively. By momentum conservation, the RIXS signal arising from such pairs of excited modes is localized within a point-like neighborhood $\mathcal{P} = \{\mathbf{q} = \mathbf{k} + \mathbf{p} \mid \mathbf{k} \in D_a,\, \mathbf{p} \in D_b\}$.

For a near-zero yet finite energy transfer $\omega$, we define the momentum integration over $\mathcal{P}$ to characterize the strength of the signature:
\begin{equation}
 S^{\mathrm{D}_a\text{-}\mathrm{D}_b}(\omega)
 \equiv\int_{\mathcal{P}}\frac{d^2q}{(2\pi)^2}\,
  I_0^{\mathrm{D\text{-}D}}(\omega,\mathbf q).
\end{equation}

According to Eq.~\eqref{eq:app sc-rixs bands}, $S^{\mathrm{D}_a\text{-}\mathrm{D}_b}(\omega)$ can be written as a two-Majorana phase-space integral over $D_a\times D_b$ with energy conservation $\omega=\epsilon_{\mathbf k}+\epsilon_{\mathbf p}$, and decomposed into constant-energy contours:
\begin{equation}
\label{eq:dd-hotspot}
\begin{aligned}
 S^{\mathrm{D}_a\text{-}\mathrm{D}_b}(\omega)
 &=\frac{\mathcal A}{2}\int_{D_a\times D_b}\!\frac{d^2k\,d^2p}{(2\pi)^4}\,
       |A_0|^2\delta(\omega-E_m)\\
 &=\frac{\mathcal A}{2(2\pi)^4}\int_0^\omega\!dE
     \oint_{C_a}\!\frac{dk_c}{v_{\mathbf k}}
     \oint_{C_b}\!\frac{dp_c}{v_{\mathbf p}}\,|A_0|^2.
\end{aligned}
\end{equation}
Here, $C_a(E)=\{\mathbf k\in D_a\mid\epsilon_{\mathbf k}=E\}$ and $C_b(\omega-E)=\{\mathbf p\in D_b\mid\epsilon_{\mathbf p}=\omega-E\}$ are the constant-energy contours around Dirac points $\mathrm{D}_a$ and $\mathrm{D}_b$, $dk_c$ ($dp_c$) is the line element along $C_a$ ($C_b$), $v_{\mathbf k}=|\nabla_{\mathbf k}\epsilon_{\mathbf k}|$ ($v_{\mathbf p}=|\nabla_{\mathbf p}\epsilon_{\mathbf p}|$) is the corresponding group velocity, and $\mathcal A$ is the sample area.  The corresponding two-quasiparticle SC-RIXS scattering amplitude $A_0(m,\mathbf k+\mathbf p)$ in the lowest positive-energy band is given by
\begin{equation}
\label{eq:dd-weight}
\begin{aligned}
 &A_0(m,\mathbf k+\mathbf p)
 =\frac{-2i}{(\Omega+i\Gamma)^2}\\
 &\quad\times
   \sum_{\lambda_r}\sum_{P:\,\mathbf r\in S_P} L_P\,
   (U_{-\mathbf k})_{\lambda_m,-1}
   (U_{-\mathbf p})_{\lambda_n,-1}\\
 &\quad\times
   e^{i\mathbf k\cdot(\boldsymbol\lambda_r-\Delta\mathbf s_m)
     +i\mathbf p\cdot(\boldsymbol\lambda_r-\Delta\mathbf s_n)}.
\end{aligned}
\end{equation}
To explicitly express the dependence of $S^{\mathrm{D}_a\text{-}\mathrm{D}_b}(\omega)$ on the energy transfer $\omega$, we introduce the contour-averaged squared amplitude,
\begin{equation}
 \big\langle |A_0|^2\big\rangle^{ab}_{E,\,\omega-E}
 \equiv
 \frac{\displaystyle
   \oint_{C_a}\!\frac{dk_c}{v_{\mathbf k}}
   \oint_{C_b}\!\frac{dp_c}{v_{\mathbf p}}\,|A_0(m,\mathbf q)|^2}
 {(2\pi)^4\rho_a(E)\rho_b(\omega-E)}.
\end{equation}
Consequently, Eq.~\eqref{eq:dd-hotspot} takes the density-of-states convolution form
\begin{equation}
\label{eq:dd dos}
 S^{\mathrm{D}_a\text{-}\mathrm{D}_b}(\omega)
 =\frac{\mathcal A}{2}\int_0^\omega\!dE\,
     \rho_a(E)\rho_b(\omega-E)\,\big\langle |A_0|^2\big\rangle^{ab}_{E,\,\omega-E} .
\end{equation}

Generically, when the contour-averaged squared amplitude approaches a finite, nonzero constant as $\omega\to 0^+$, the low-energy scaling of each channel is governed directly by the two-particle density of states. For two linear Dirac cones with $\rho_a(E)\propto E$ and $\rho_b(\omega-E)\propto\omega-E$, the locally integrated SC-RIXS intensity around the hotspot $\mathbf{q}_0=\mathbf{D}_a+\mathbf{D}_b$ scales as $\omega^3$ in the D--D channel:
\begin{equation}
\label{eq: DD w3}
\begin{aligned}
 S^{\mathrm{D}_a\text{-}\mathrm{D}_b}(\omega)&=\frac{\mathcal A}{2}
  \int_0^\omega\!dE\,\rho_a(E)\rho_b(\omega-E)\\
 &\quad\times\langle |A_0|^2\rangle^{ab}_{E,\,\omega-E}\propto\omega^3.
\end{aligned}
\end{equation}

The momentum-transfer regions and locally integrated SC-RIXS intensities for the remaining two channels (D--N and N--N) are summarized below:
\begin{itemize}
\item \emph{D--N channel}: For a pair consisting of a Dirac point and a nodal line, the SC-RIXS signal at near-zero energy transfer $\omega$ is localized within a line-like neighborhood $\mathcal{P}=\{\mathbf{q}=\mathbf{k}+\mathbf{p}
\mid \mathbf{k}\in D_a,\,\mathbf{p}\in N_\nu\}$. Owing to the linear density of states $\rho_a(E)\propto E$ of the Dirac cone and the finite zero-energy density of states $\rho_\nu(E)\propto E^0$ of the nodal line, the integrated intensity over this momentum-transfer region scales quadratically as $\omega^2$:
\begin{equation}
\label{eq: DN w2}
\begin{aligned}
 S^{\mathrm{D}_a\text{-}\mathrm{N}_\nu}(\omega)&=\mathcal A
  \int_0^\omega\!dE\,\rho_a(E)\rho_\nu(\omega-E)\\
 &\quad\times\langle |A_0|^2\rangle^{a\nu}_{E,\,\omega-E}\propto\omega^2,
\end{aligned}
\end{equation}
\item \emph{N--N channel}: For a pair of nodal lines, the SC-RIXS signal at near-zero energy transfer $\omega$ is distributed over a surface-like (two-dimensional) neighborhood $\mathcal{P}=\{\mathbf{q}=\mathbf{k}+\mathbf{p}
\mid \mathbf{k}\in N_\nu,\,\mathbf{p}\in N_\mu\}$. Since both nodal lines possess finite zero-energy densities of states, $\rho_\nu(E)\propto E^0$ and $\rho_\mu(\omega-E)\propto E^0$, the integrated intensity over this momentum-transfer region scales linearly as $\omega$:
\begin{equation}
\label{eq: NN w1}
\begin{aligned}
 S^{\mathrm{N}_\nu\text{-}\mathrm{N}_\mu}(\omega)&=\frac{\mathcal A}{2}
  \int_0^\omega\!dE\,\rho_\nu(E)\rho_\mu(\omega-E)\\
 &\quad\times\langle |A_0|^2\rangle^{\nu\mu}_{E,\,\omega-E}\propto\omega.
\end{aligned}
\end{equation}
\end{itemize}

\subsection{Low-energy SC-RIXS extinction}
\label{App:SC-RIXS extinction}

For a given two-Majorana final state $\ket{m}$, multiple interaction paths can contribute simultaneously and therefore interfere coherently in the total SC-RIXS amplitude, $A_0(m,\mathbf k+\mathbf p)=\sum_{\boldsymbol\lambda_r}\sum_{P:\,\mathbf r\in S_P}A_{0,P}$, as given by Eq.~\eqref{eq:dd-weight}. Destructive interference among these paths can suppress the leading phase-space scaling in Eqs.~\eqref{eq: DD w3}--\eqref{eq: NN w1}, giving rise to low-energy extinction.

This destructive interference is realized at A1 and B1 [Fig.~\ref{fig:SC-RIXS}(a,b)], where valley pairs $(K,K')$, $(K',K')$, and $(K,K)$ generate hotspots near $\Gamma$, $K$, and $K'$ (modulo reciprocal lattice vectors). For any fixed two-Majorana state $(\mathbf k,\mathbf p)$ near one of these valley pairs, the three paths $P$, $RP$, and $R^2P$ related by a $2\pi/3$ rotation $R$ about the vacancy $\mathbf r$ contribute to the same final state. In a $C_3$-symmetric `0-flux' gauge, $R$ preserves both $L_P$ and the endpoint sublattices, so all three paths share identical $U$-matrix elements. The only difference among the three paths lies in their phase factors $e^{i\mathbf k\cdot(\boldsymbol\lambda_r-\Delta\mathbf s_m)+i\mathbf p\cdot(\boldsymbol\lambda_r-\Delta\mathbf s_n)}$ in Eq.~\eqref{eq:dd-weight}, which differ by factors of $e^{\pm 2\pi i/3}$ at the valley centers. To zeroth order in the momentum deviations from the valleys, each $C_3$ triplet therefore cancels identically: $A_{0,P}+A_{0,RP}+A_{0,R^2P}=A_{0,P}(1+e^{2\pi i/3}+e^{-2\pi i/3})=0$.

At small finite $\omega$, the momenta deviate from the valley centers by $|\delta\mathbf k|\simeq E/v_a$ and $|\delta\mathbf p|\simeq(\omega-E)/v_b$, where $v_a$ and $v_b$ are the respective Dirac velocities. For each fixed $(\mathbf k,\mathbf p)$, the $U$-matrix elements remain identical across the $C_3$ triplet, whereas the relative phase factors shift by $O(\omega)$, leaving a net amplitude of $O(\omega)$. Numerically, this linear contribution survives the summation over all triplets and vacancy sublattices at A1 and B1, yielding $\langle |A_0|^2\rangle^{ab}_{E,\omega-E}=O(\omega^2)$. Substituting this behavior into Eq.~\eqref{eq:dd dos} introduces two additional powers of $\omega$ at all three hotspots, thereby reproducing the $\omega^5$ scaling in the pure Kitaev limit~\cite{Halasz2016Rixs}.

In contrast, at A3 and B2, the six additional Dirac points form three pairs of opposite momenta located away from $K$ and $K'$. For these pairs, $C_3$ symmetry no longer locks the relative phases within each triplet to $2\pi/3$; moreover, a $2\pi/3$ rotation maps a final state near one pair to an orthogonal state near another, whose intensities add incoherently in Eq.~\eqref{eq:app sc-rixs intensity}. Consequently, the destructive interference is lifted and the generic $\omega^3$ scaling is restored at $\Gamma$, leaving only the six Brillouin-zone corners suppressed to $\omega^5$.

In the remaining flux sectors, the interference structure is more intricate: numerically, among the displayed D--D hotspots, only $\Gamma$ exhibits $\omega^5$ scaling in the `$\pi$-flux' sector [C1--C4 in Fig.~\ref{fig:SC-RIXS}(c)], while all 19 hotspots scale as $\omega^3$ in the `$(0\pi\pi)$-flux' sector [D1 and D2 in Fig.~\ref{fig:SC-RIXS}(d)]. Wherever present in Fig.~\ref{fig:SC-RIXS}, the D--N and N--N channels retain their leading $\omega^2$ and $\omega$ scalings.

\end{document}